\documentclass[11pt,a4paper]{article}

\usepackage{graphicx}
\usepackage{subcaption}
\usepackage{xcolor}
\usepackage{amsmath} 
\usepackage{amssymb} 
\usepackage{amsmath}
\usepackage{cite}
\usepackage{float}
\usepackage{braket}
\usepackage[T1]{fontenc}
\usepackage{titlesec}
\usepackage{booktabs}
\usepackage{bm}
\usepackage{mathrsfs}
\usepackage{xurl} 
\usepackage[pdftex,colorlinks=true,
pdfstartview=FitV,
linkcolor= linkcolor,
citecolor= linkcolor,
urlcolor= linkcolor,
hyperindex=true,
hyperfigures=false]
{hyperref}

\newcommand{\ls}{\ell_s}

\newcommand{\cF}{\mathcal{F}}
\newcommand{\cT}{\mathcal{T}}
\newcommand{\vol}{\operatorname{vol}}

\newcommand{\dd}{\mathrm d}
\allowdisplaybreaks

\titleformat{\paragraph}
{\normalfont\normalsize\bfseries}{\theparagraph}{1em}{}
\titlespacing*{\paragraph}
{0pt}{3.25ex plus 1ex minus .2ex}{1.5ex plus .2ex}
\newcommand{\be}{\begin{equation}}
\newcommand{\ee}{\end{equation}}
\newcommand{\bpm}{\begin{pmatrix}}
\newcommand{\epm}{\end{pmatrix}}
\newcommand{\eps}{\varepsilon}

\newcommand{\MP}{M_{\rm P}}

\newcommand{\Qvec}{\bm Q}
\newcommand{\thvec}{\bm\vartheta}

\newcommand{\ii}{\mathrm{i}}

\usepackage{tabularx} 
\usepackage{psfrag} 

\usepackage{eurosym} 
\def\?{\euro{}}
\usepackage{footnote}
\usepackage{tablefootnote}

\usepackage{color} 
\usepackage{mathtools}

\definecolor{linkcolor}{rgb}{0,0,0.6} 
\usepackage{fancyhdr} 

\numberwithin{equation}{section}
\begin{document}

\begin{titlepage}

	\begin{center}

	\vskip .5in 
	\noindent

	{\Large \bf{Backreacted domain-walls in scale-separated AdS vacua}}

	\bigskip\medskip

	 Vincent Menet  \\

	\bigskip\medskip
	{\small 
Laboratoire de Physique Th\'eorique et Hautes Energies - LPTHE\\
Sorbonne Universit\'e, 4 Place Jussieu, 75005 Paris, France}

	\vskip .5cm 
	{\small \tt  vincent.menet@lpthe.jussieu.fr}
	\vskip .9cm 
	\end{center}

	\noindent
We study Einstein-scalar-membrane systems in four-dimensional asymptotically AdS spacetimes. We then focus on domain-walls coming from D6-branes compactified on internal four-cycles in the skew-whiffed DGKT EFT. We investigate the dynamics of the domain-wall in the presence of an axionic tachyon having a mass above the BF bound. We find that upon coupling the wall to gravity and the EFT scalars, the domain-wall dynamics depend of the boundary conditions for the tachyon. The extremal probe domain-wall remains extremal in standard quantization of the tachyon, while it becomes super-extremal in alternative quantization, potentially triggering vacuum decay. We also investigate walls with tachyonic double- and triple-trace boundary conditions. Remarkably, we find distinct triple-trace wall solutions with different radii and stability properties, even though they share the same EFT,
parent vacua, membrane charge and holographic boundary condition.

\noindent

	\vfill
	\eject

	\end{titlepage}

\tableofcontents

\newpage
\section{Introduction}

There is a variety of interesting corners in the string compactification landscape. The set of vacua with separated scales for the compact and extended dimensions is one of them. For AdS spacetimes, this corner of the landscape is intimately tied to holography, since it is related to the question of how many bulk dimensions a putative dual CFT can accommodate.

The set of vacua breaking supersymmetry is another interesting corner of the landscape vacua. Without the energy positivity provided by supersymmetry \cite{Gibbons:1976ue,Cvetic:1992st}, are they all subject to instabilities \cite{Ooguri:2016pdq}?

The non-supersymmetric AdS DGKT vacua sit at the intersection between these two corners of the landscape. They do so in a particularly interesting way, as they differ from their celebrated supersymmetric counterparts \cite{DeWolfe:2005uu} only by the sign of their internal RR four-form flux. This allows these ``skew-whiffed'' vacua to share many properties with their supersymmetric cousins. One of them concerns their non-perturbative stability.

Fundamental tools to probe non-perturbative instabilities are domain-walls. Indeed, domain-walls in AdS could mediate false vacuum decay if they are self-repulsive enough. If they are too self-attractive, they cannot nucleate. At the edge of these two regimes are extremal walls. In a BPS vacua, preserving supersymmetry enforces the wall to be extremal. Remarkably, classical probe domain-walls in skew-whiffed DGKT vacua are extremal, without any constraints on their dynamics coming from BPSness. It is then natural to wonder if quantum, stringy or backreaction corrections could spoil the extremality of the wall, rendering the skew-whiffed DGKT vacua subject to instabilities. 

The quantum corrections to the domain-wall coming from the compactification of a D4-brane on an internal holomorphic two-cycle has been considered in \cite{Montero:2024qtz}, for the supersymmetric DGKT case. The corrections do spoil extremality and make the wall more self-attractive. However, no similar corrections have been considered in the skew-whiffed case. 

In this paper, we attack this problem from the angle of backreaction. We focus on domain-walls that are compactified D6-branes instead, wrapping ``calibrated'' four-cycles, in a sense made precise in the text. We couple the extremal probe domain-wall to gravity and scalars, and investigate its effect on the extremality of the probe wall. As ten-dimensional backreaction is challenging to account for, we consider its backreation in the four-dimensional DGKT EFT setup \cite{Marchesano:2021ycx,Marchesano:2022rpr}. 

One important aspect of this EFT is the presence of an axionic tachyon with mass $m^2L^2=-2$, above the BF bound. One of the main finding of this paper is that the dynamics of the backreacted domain-walls we construct are sensitive to the AdS boundary conditions for the tachyon. Since the boundary conditions of this modes is fundamental to its holographic interpretation, this results ties together holography and vacuum stability intimately.

This tachyon admits distinct viable boundary conditions, restricting its behaviour at the AdS boundary. It asymptotically behaves as
\begin{equation}
\phi=\alpha e^{-r/L}+\beta e^{-2r/L}+\cdots,
\end{equation}
with $r$ the radial AdS direction. Two natural boundary conditions preserving the asymptotic AdS isometry are $\alpha=0$ or $\beta=0$. In the holographic context, they are respectively called source-free standard and alternative quantizations, and they differ by their interpretation of which exponential fall-off encodes the source and which one encodes the condensate of the alleged dual conformal operator \cite{Klebanov:1999tb}\footnote{There are additional viable quantizations when one considers deformed CFTs.}. 

For the skew-whiffed DGKT vacua, it remains an open question to determine if both quantizations are compatible with type IIA UV completion, or if only one of them is, and if so which one. 

Remarkably, the existing literature has found no qualitative distinction between the two quantizations. A criterion constraining the conformal dimensions of scalar modes based on holographic consistency was constructed in \cite{Bobev:2025yxp}, and both the standard and alternative quantization passed the test for the skew-whiffed DGKT tachyon. Recently, a positive mass theorem within a fixed flux sector was constructed for skew-whiffed DGKT vacua with tachyons, strengthening the case for vacuum stability \cite{Engelhardt:2026yzk}. It was however applicable to both source-free quantizations.

In contrast with these results, our backreacted domain-walls will distinguish the two quantizations. We will argue that when coupled to gravity and the EFT scalars, the extremality of the membrane is preserved in the source-free standard quantization, but spoiled in source-free alternative quantization. For the latter, the resulting backreacted wall is more self-repulsive, and as such is a candidate to mediate vacuum decay. We further study the stability of the resulting domain-wall, within a two-dimensional off-shell ansatz. We also construct similar domain-walls with double- and triple-trace boundary conditions, for which the putative dual CFT is deformed. Remarkably, in some cases we find two instantons with distinct radii and stability properties, even though they share the same EFT,
parent vacua, membrane charge and holographic boundary condition. 

The paper is organised as follows. In section \ref{sec:general}, we discuss the general dynamics of Einstein-scalar-membrane systems in AdS$_4$. In section \ref{sec:DGKT}, we introduce the skew-whiffed DGKT EFT and the D6 domain-walls of interest. In section \ref{sec:walls}, we construct backreacting planar walls interpolating between two skew-whiffed DGKT vacua. Section \ref{sec:finite} is devoted to expanding domain-walls, their interplay with AdS boundary conditions and their interpretation as vacuum decay mediating instantons. Finally, we discuss the implications of our results for the stability of some skew-whiffed DGKT vacua.
\section{The general Einstein-scalar-membrane system}\label{sec:general}
In this paper, we investigate backreacting D-branes in AdS$_4$ scale separated type II vacua. These are domain-walls in AdS, while wrapping cycles in the internal geometry. These branes will be treated within the realm of lower-dimensional EFT, so in this section we first discuss codimension-one branes in four dimensions, coupled with scalars and gravity.
\subsection{The four-dimensional setup}
We consider a domain-wall brane embedded in a four-dimensional asymptotically AdS spacetime $M$ in the presence of $N$ three-form potentials $A^i_3$, $i=1,...,N$, and $n$ scalar fields $\phi^a$, $a=1,...,n$. The three-forms have top-form field-strengths $F_4^i=\dd A_3^i$, and the brane is extended along a three-dimensional submanifold $\Sigma$. 

We allow the brane to couple with both the scalars and gravity. The scalars can therefore have non-trivial profiles across the brane. The Lorentzian action is
\begin{align}
 S&=\int_{M}\sqrt{-g}\,\dd^4x
 \left[\frac{\MP^2}{2}R
 -\frac{\MP^2}{2}G_{ab}(\phi)\partial \phi^a\partial \phi^b
 -\widetilde{V}(\phi)\right]\nonumber\\
 &\quad-\int_\Sigma \dd^3y\sqrt{-h}\mathcal{T}(\phi)\,
 +\int_\Sigma q_{i}\,A_3^i\label{eq:effL}\\
 &\quad+S_{F_4}+S_{\rm GHY}+S_{\rm ct}.\nonumber
 \end{align}
 The first line defines the Einstein-scalar system in a standard way, with $M_P$ the four-dimensional Planck mass, $R$ the Ricci scalar, $G_{ab}(\phi)$ the scalar metric and $\widetilde{V}(\phi)$ the scalar potential. 

 The second line contains the standard DBI and WZ brane actions, $S_\text{DBI}$ and $S_\text{WZ}$, with $\mathcal{T}(\phi)$ the scalar-dependent brane tension, $\gamma$ the pullback metric on the worldvolume of the brane, and $q_i$ the brane charge, defined more precisely later on. 

$S_{\rm GHY}=\int_{\partial M}\dd^3y\sqrt{-\gamma}\, K$ is the usual Gibbons-Hawking-York boundary term, with $K$ the trace of the extrinsic curvature on the outer regulating surface, and $\gamma$ its induced metric.

$S_{\rm ct}$ contains holographic renormalization counterterms. For now we leave them as general AdS boundary contributions, and we will discuss some specific incarnations in the following sections.

 While the quantities entering this action stand on their own in a four-dimensional theory, in the EFT context they can be inherited from high energy physics: in our later compactification setup, they will be defined by the higher dimensional theory.

\subsection{Integrating out the three-form potential}

 In what follows, we investigate the four-form action $S_{F_4}$ and its interplay with the WZ brane action $S_\text{WZ}$. It will lead us to a remarkably simple expression for the overall action, achieved by integrating out the three-form potentials. This is inspired by results in specific supersymmetric setups in \cite{Bandos:2018gjp,Bandos:2023yyo}, our contribution here is to make the discussion general. 
 
 We start off with coupling the four-forms with the scalars in the following way
\begin{align}
\hat{S}\equiv S_{F_4}+S_{\text{WZ}}&=
\int_M
\frac12Z_{ij}(\phi)F_4^iF_4^j+
\vartheta_i(\phi)F_4^i\nonumber\\
&\quad+\int_\Sigma q_i A_3^i
+S_{\rm boundary}\, ,\label{eq:eqF4}
\end{align}
with the boundary term discussed below. The second term in the first line is a natural gauge invariant coupling between the scalars and the top-form fields, with $\vartheta_i(\phi)$ a collection of general functions of the scalars. We now go off-shell, introducing two auxiliary fields $f^i$ and $Q_i$ to get

\begin{align}
 \hat{S}[A_3,f,Q,z]
 &=\int_M\left[\frac12 Z_{ij}(\phi)f^if^j
       +\bigl(\vartheta_i(\phi)-Q_i\bigr)f^i\right]\vol\nonumber\\
 &\quad+\int_M Q_i\,\dd A_3^i
  +\int_\Sigma q_{i}\,A_3^i
  +S_\text{boundary} , \label{eq:masterL}
 \end{align}
 with vol the four-dimensional Lorentzian volume form. Integrating out $Q_i$ would put the top-form fields back on-shell: $\frac{\delta \hat S}{\delta Q_i}=0\,\Rightarrow\,
 \dd A_3^i=f^i\vol\equiv F^i_4$, so in that sense the $f^i$ represent the off-shell top-form fields.  As for the $Q_{i}$'s, they can be thought of as canonical momenta for the $A_3^i$ fields.  
 
 We now integrate out the three-forms. We learn that if we take
    \begin{equation}
    S_\text{boundary}=-\int_{\partial M_\infty}Q_iA_3^i,\label{eq:boundaryQ}
    \end{equation} with $Q_i$ reaching its constant asymptotic value at the boundary of AdS, we have
 \begin{equation}
 \frac{\delta \hat S}{\delta A_3^i}=0\quad\Rightarrow\quad
 \dd Q_i=q_{i}\delta_\Sigma,\quad
 \dd Q_i=0\, \text{on }M\setminus\Sigma\, .
 \label{eq:ELa}
\end{equation}
$\delta_\Sigma$ is a distributional one-form localising $\Sigma$. The boundary contribution \eqref{eq:boundaryQ} therefore enforces constant $Q_i$ away from the membrane, and jumps at its location. This behaviour is consistent with interpreting the $Q_i$ as Page charges, delineating different Page-flux sectors on each side of the membrane, as we will discuss in the next sections.

We introduce an outward-increasing radial coordinate $r$, and $Q_{i\pm}$, defined on each side of the membrane located at $r=R$. We therefore have
\begin{equation}
 Q_i(r)=Q_{i-}\Theta(R-r)+Q_{i+}\Theta(r-R),\qquad
 Q_{i+}-Q_{i-}=q_i\, .
 \label{eq:radialQ}
\end{equation} 
Coming back to evaluating the action $\hat S$, plugging in \eqref{eq:boundaryQ} and using \eqref{eq:ELa} makes the second line vanish, cancelling the WZ contribution in the process. We are left with
\begin{align}
 \hat{S}[f,Q,z]
 &=\int_M\left[\frac12 Z_{ij}(\phi)f^if^j
       +\bigl(\vartheta_i(\phi)-Q_i\bigr)f^i\right]\vol\, .\label{eq:Aout}
 \end{align}
 Now integrating $f_i$ out gives
 \begin{equation}
 \frac{\delta \hat S}{\delta f^i}=0\quad\Rightarrow\quad
 f_i=Z^{-1ij}(Q_j-\vartheta_j(\phi)),
 \label{eq:fouteom}
\end{equation}
yielding $\hat{S}[Q,z]=\int_M-V_Q(\phi;Q)\vol$, with
\begin{align}
V_Q(\phi;Q)=\frac12 Z^{-1ij}(\phi)\bigl(Q_i-\vartheta_i(\phi)\bigr)(Q_j-\vartheta_j(\phi)\bigr).\label{eq:fout}
 \end{align}
This single potential term depends only on the scalars and on the constant values of the $Q_i$'s on each side of the membrane. All in all the complete Einstein-scalar-membrane action reads
\begin{align}
 S&=\sum_{\sigma=\pm}\int_{M_\sigma}\sqrt{|g|}\,\dd^4x
 \left[\pm\frac{\MP^2}{2}R
 \mp\frac{\MP^2}{2}G_{ab}(\phi)\partial z^a\partial z^b
 \mp V(\phi;Q_\sigma)\right]\nonumber\\
 &\quad\mp\int_\Sigma \dd^3y\sqrt{|\gamma|}\mathcal{T}(\phi)\,
 \pm S_{\rm GHY}+S_{\rm ct}, \label{eq:4dS}
 \end{align}
 with $V(\phi;Q_\sigma)=\widetilde{V}(\phi)+V_Q(\phi;Q_\sigma)$, and here we took the upper (lower) sign to correspond to the Lorentzian (Euclidean) action\footnote{When the action is split on each side of the membrane, each have an additional GHY boundary contributions at the membrane $\Sigma$.}. We wrote both signatures because there are two types of backreacting membranes of interest: the static walls, separating two distinct vacua, and the walls with finite-radius, potentially responsible for false vacuum decay. The former is commonly treated in Lorentzian signature, while it is convenient to study the latter first as an Euclidean instanton, before analytical continuation back to Lorentzian signature. 
 \subsection{Bulk and membrane equations}
We can now establish the equations of motion for the Einstein-scalar-membrane system.

    In the probe approximation, where backreaction and scalar coupling is neglected, a membrane is extremal when its DBI and WZ contributions balance out to leave a static wall. However, when the gravitational self-attractive force of the wall is weaker than its WZ counterpart, the membrane can grow and turn into an expanding bubble\footnote{It does so if the corresponding instanton is a saddle \cite{Coleman:1980aw}.}.

When coupling to gravity and scalars, the delineation between attractive and repulsive forces is not so clear cut, so one rely on the criterion to distinguish static walls and expanding bubbles: whether or not the corresponding Euclidean instanton has a finite-radius. Indeed, the static wall can be thought of as the critical radius-to-infinity limit of the finite-radius wall. In that sense, it is a planar wall.

\subparagraph{Planar-wall} 

For a planar wall, we introduce the following convenient foliation of the asymptotically AdS spacetime
\begin{equation}\label{eq:planaransatz}
  \dd s^2=\dd r^2+e^{2A(r)}\eta_{ij}\dd y^i\dd y^j,
  \qquad i,j=0,1,2.
\end{equation}
From now on, we work in four-dimensional Planck units, unless stated otherwise. Plugging the metric \eqref{eq:planaransatz} into the Lorentzian action \eqref{eq:4dS} and varying with respect to the scalars, $g_{rr}$ and $A(r)$ yields the bulk equations
\begin{subequations}\label{eq:planareq}
\begin{align}
\phi^{a\prime\prime}+\Gamma^a_{bc}\phi^{b\prime}\phi^{c\prime}+3A'\phi^{a\prime}&=G^{ab}\partial_bV,\label{eq:planarscalar}\\
 3A'^2&=\frac12G_{ab}\phi^{a\prime}\phi^{b\prime}-V,\label{eq:planarconstraint}\\
 A''&=-\frac12G_{ab}\phi^{a\prime}\phi^{b\prime}.\label{eq:Asecond}
\end{align}
\end{subequations}

The prime here denotes derivative with respect to $r$. The scalar variation also produce membrane contributions, defining the scalar junction conditions
\begin{equation}\label{eq:scalarjunction}
 G_{ab}[\phi^{b\prime}]=\partial_a T,
\end{equation}
which should be considered together with the continuity of the scalars across the membrane $[\phi^a]=0$. Here our orientation convention is $[X]=X_+-X_-$.

Finally, the variation with respect to the induced metric at the membrane gives the Israel relation
\begin{equation}\label{eq:planarisrael}
 [A']=-\frac12 T.
\end{equation}
\subparagraph{Finite-radius wall}
We consider finite-radius walls that are spherically symmetric. A convenient foliation of the asymptotically AdS spacetime is therefore
\begin{equation}\label{eq:O4ansatz}
 \dd s_E^2=\dd\rho^2+a(\rho)^2\dd\Omega_3^2.
\end{equation}
The corresponding bulk equations are
\begin{subequations}\label{eq:finiteeq}
\begin{align}
\phi^{a\prime\prime}+\Gamma^a_{bc}\phi^{b\prime}\phi^{c\prime}+3\frac{a'}{a}\phi^{a\prime}&=G^{ab}\partial_bV,\label{eq:O4scalar}\\
a'^2&=1+\frac{a^2}{3}\left(\frac12G_{ab}\phi^{a\prime}\phi^{b\prime}-V\right),\label{eq:O4constraint}\\
a''&=-\frac{a}{3}\left(
G_{ab}\phi^{a\prime}\phi^{b\prime}+V
\right).
\end{align}
\end{subequations}

The prime now denotes derivative with respect to $\rho$. The scalar and Israel junction conditions are now  
\begin{equation}\label{eq:bubbleisrael}
  G_{ab}[\phi^{b\prime}]=\partial_a T,\qquad\left[\frac{a'}{a}\right]=-\frac{T}{2}.
\end{equation}
    Finite-radius walls must additionally admit regular interiors: at a smooth origin $\rho=0$ this is
\begin{equation}\label{eq:origin}
 a(0)=0,\qquad a'(0)=1,\qquad \phi^{a\prime}(0)=0.
\end{equation}

A question of fundamental physical importance is the nature of the interior of a finite-radius wall. Outside the membrane, asymptotically, one has an AdS vacua, but inside? A first hint is the situation in the absence of a physical membrane. A spherical Euclidean instanton then simply encodes the scalar evolution, and it was shown that there can be no tunnelling to an exact AdS vacua at the centre of this instanton \cite{Coleman:1980aw,Ghosh:2021lua}. This is because reaching a critical point of the potential at the centre of the instanton imposes everywhere constant scalar profiles. Here we mean reaching the vacua at $\rho_\ast$ in the following sense
\begin{equation}
   \phi(\rho_\ast)=\phi_\text{vacua},\qquad \phi'(\rho_\ast)=0.
\end{equation}

However, the proof implicitly relies on continuity of the scalar derivatives, which jump in the presence of our charged membranes. We can therefore conclude that, in contrast to the smooth instanton case, the scalars \emph{can} reach an AdS vacua at the centre of our membrane, but in that case they must be constant in the entire region enclosed by our membrane. This argument naturally extends to reaching a vacua anywhere in the interior. This would correspond to the scalars having a non-trivial profile only in the outside region. Alternatively, the only other option is for the scalars to evolve inside the membrane without reaching an AdS vacua anywhere in the membrane. 

The first scenario can only be realised for membranes that are probe super-extremal and satisfying a no-force identity. We prove this statement in appendix \ref{app:noforce}.

In this section, we presented the membrane dynamics for the general Einstein-scalar-membrane system. The rest of this paper is devoted to a sharp application: use it as an EFT for domain-wall D$p$-branes in ten-dimensional AdS$_4\times \mathcal M_6$ scale separated massive type IIA vacua. 

\section{A skew-whiffed DGKT vacua and its domain-wall}\label{sec:DGKT}

In this section, we write down a concrete example of a well known AdS$_4$ scale separated massive type IIA vacua on the DGKT orientifold. These are an explicit incarnation of the ``skew-whiffed'' DGKT vacua \cite{Narayan:2010em,Marchesano:2019hfb}, in the sense that the internal four-form sign is flipped with respect to the supersymmetric DGKT vacua \cite{DeWolfe:2005uu}. These vacua have also been called A1-S1$-$ vacua, in reference to their specific branch in a larger landscape of vacua \cite{Marchesano:2019hfb}.

The four-dimensional EFTs of DGKT-like vacua have been discussed at length in the literature, from various angles \cite{Herraez:2018vae,Marchesano:2019hfb,Marchesano:2022rpr,Bobev:2025yxp}, so our presentation of the EFT setup will be brief. The motivation lies in the discussion of the quantization of a given tachyonic mode, and the subsequent explicit construction of backreacted D-branes embedded in the four-dimensional EFT of these vacua. We adopt the conventions of \cite{Marchesano:2019hfb}.
\subsection{The DGKT potential in the scalar-membrane context}

Our starting geometry is the standard DGKT orbifold and O6 orientifold \cite{DeWolfe:2005uu,Junghans:2023yue}
\begin{equation}
  \mathcal M_6=T^6/(\mathbb Z_3\times\mathbb Z_3),
  \qquad \sigma:z^i\longmapsto\bar{z}^i.
\end{equation}
We will restrict our construction to the untwisted moduli, meaning that we don't resolve the 9 orbifold singularities. It would be standard to do so, but the D-branes we consider later on will not intersect with these singularities, so the would-be additional $9+9$ scalars --the twisted K\"ahler moduli-- are expected to play only a sub-leading role. 

We introduce three standard harmonic two- and four-forms $\omega_i,\,\widetilde\omega^{\,j}$ such that
$\ls^{-6}\int_{\mathcal M_6}\omega_i\wedge\widetilde\omega^{\,j}=\delta_i{}^j$ with $i=1,2,3$. The K\"ahler form and geometric K\"ahler potential are
\begin{equation}
  J=t^i_0\,\omega_i,\qquad  \mathcal K=\kappa_{ijk}t^i_0t^j_0t^k_0
\end{equation}
with $\kappa_{ijk}=\ls^{-6}\int_{\mathcal M_6}\omega_i\wedge\omega_j\wedge\omega_k$. We also define $\kappa\equiv\kappa_{123}$. The standard complexified K\"ahler moduli and axio-dilaton multiplet are
\begin{equation}
  T^i_0=b^i_0+\ii t^i_0,
  \qquad U_0=\xi_0+\ii u_0,
\end{equation}
with $B=b^i_0\omega_i$.
We consider no complex-structure moduli in this construction. We therefore have four saxions $(t^i_0,u_0)$ and four axions $(b^i_0,\xi_0)$. 

Our flux conventions are
\begin{equation}
 \hspace{-0.3cm}\ls\overline G_0=-m,\quad
 \ls^{-1}\int_{\widetilde\pi^{\,a}}\overline G_2=m^i,\quad
 \ls^{-3}\int_{\pi_i}\overline G_4=-e_i,\quad
 \ls^{-5}\int_{\mathcal{M}_6}\overline G_6=e_0,\quad \ell_s^{-2}\int_{B^0}\overline{H}=h.
 \label{eq:periods}
\end{equation}
Here the $\overline{G}_i$ are the internal RR form-fluxes, $\overline{H}$ is the NS three-form, and $m$ is the Romans mass. $B^0$, $\pi_i$ and $\widetilde{\pi}^{\,i}$ are defined in \cite{Marchesano:2019hfb}. We consider no space-filling D6-branes, such that the O6 tadpole simply imposes $mh=-2$. 

The total K\"ahler potential and superpotential are
\begin{align}
  K_0&=-\log\left(\frac43 \mathcal K\right)-4\log u_0,\label{eq:Kphys}\\
 \ell_s\, W_0&=e_0+e_iT^i_0+\frac12\kappa_{ijk}m^iT^j_0T^k_0   +\frac{m}{6}\kappa_{ijk}T^i_0T^j_0T^k_0+hU_0.\label{eq:Wphys}
\end{align}
The four-dimensional scalar potential is the usual\footnote{The indices $I,J=1,...,4$ are such that $\Phi^I\equiv(T^i_0,U)$, $\bar\Phi^{\bar I}\equiv(\bar T^i_0,\bar U)$.} $V_0=e^{K_0}\left(K_0^{I\bar J}D_IW_0\overline{D_JW_0}-3| W_0|^2\right)$ with $D_IW_0=\partial_IW_0+(\partial_IK_0)W_0$. Expanding this potential, it takes precisely the general form of the previous section
\begin{equation}
    V_0=\widetilde{V}+V_Q\, ,
\end{equation} with $V_Q$ as in \eqref{eq:fout}\footnote{This was to be expected, given the succesful efforts to write the scalar potential as a bilinear in the flux-axion polynomials  \cite{Herraez:2018vae,Marchesano:2019hfb}. Our $Z_{ij}$ is the same as \cite[(2.20)]{Herraez:2018vae}, but in the shifted Page-flux basis rather than the flux-axion polynomial one.}, and
\begin{align}
  \Qvec&=(e_0,e_i,m^i,m)^T,\\
  \thvec&=-h\xi_0\,(1,0_{\times3},0_{\times3},0)^T,
 \end{align}
 together with
 \begin{equation}
 \widetilde V =\ell_s^{-2}e^K\bigl( h^2u^2_0+\frac43mh\mathcal K u_0\bigr).\label{eq:Vother}
\end{equation}
 This makes the connexion with the four-dimensional discussion of the previous section transparent. From a top-down perspective, the potential 
 $V_Q$ is inherited from the RR sector, with $\Qvec$ the collection of RR fluxes. From the four-dimensional Einstein-scalar-membrane point of view, we established that $\Qvec$ is constant but different on each side of the membrane; this provides a natural incarnation for the membrane as a D$p$-brane, making some otherwise constant RR flux quanta jump one unit. The function $\thvec$ is a simple RR axion shift.
 
 The potential $\widetilde{V}$ then encodes everything that is not descending from the RR sector: it is simply inherited from the NS flux and O6-planes contributions. 

We are only lacking the moduli metric $G_{ab}$. Arranging our eight scalars as $\phi^a=(t^i_0,u_0,b^i_0,\xi_0)$, it reads
\begin{equation}\label{eq:realmetric}
 G_{ab}=\mathrm{diag}\!\left(
 \frac{1}{2(t^i_0)^2},\frac{2}{u_0^2},
 \frac{1}{2(t^i_0)^2},\frac{2}{u_0^2}
 \right).
\end{equation}
\subsection{Parent vacua}\label{sec:basis}
In what follows, it will be practical to work in a flux and moduli basis tailored to a given skew-whiffed DGKT vacua. One can define such a basis for every skew-whiffed DGKT vacua. First shift its fluxes and moduli as
\begin{alignat}{3}
 e_i&\rightarrow e_i-\frac{1}{2m}\kappa_{ijk}m^jm^k\equiv\widehat e_i,\qquad
  &&e_0&&\rightarrow e_0-\frac{e_im^i}{m}
              +\frac{\kappa_{ijk}m^im^jm^k}{3m^2}\equiv \widehat e_0\\
 T^i_0&\rightarrow T_0^i+m^i/m,\qquad
 &&U_0&&\rightarrow U_0+\widehat e_0/h
 \end{alignat}
These shifts are motivated by the axion stabilisation conditions: at a given vacua, the axions are $b_p^i=-m^i/m$ and $\xi_p=-\widehat e_0/h$. The shifts then effectively cancel the axions in this basis \cite{DeWolfe:2005uu, Marchesano:2019hfb}. For a vacua with vacuum saxions $(t^i_p,u_p)$, we now rescale our moduli and define
\begin{equation}
 T^i=\frac{T_0^i+m^i/m}{t^i_p}\equiv b^i+\ii t^i,\qquad
 U=\frac{U_0+\widehat e_0/h}{u_p}\equiv\xi+\ii u.
 \end{equation}
 The above shift and rescaling allow to get rid of the superpotential terms quadratic in the complex K\"ahler moduli, and to simplify drastically the remaining terms. Indeed, the saxion stabilisation conditions can be written as
 \begin{equation}\label{eq:flux-scales}
 \widehat e_i t^i_p
   =\frac35 s\,m\kappa t^1_pt^2_pt^3_p,
 \qquad
 h u_p=-\frac85 m\kappa t^1_pt^2_pt^3_p,
 \qquad s=\pm1.
\end{equation}
Here we don't sum over $i$. $s$ is positive for the supersymmetric DGKT vacua, and negative for the non-supersymmetric skew-whiffed DGKT vacua. Using these relations, we can rewrite the K\"ahler potential and superpotential in this basis as
 \begin{align}
  W_s&=T^1T^2T^3+\frac{3s}{5}(T^1+T^2+T^3)-\frac85 U,
       \label{eq:Wuniv}\\
  K&=-\log(8t^1t^2t^3)-4\log u.\label{eq:Kuniv}
\end{align}
These are globally rescaled with respect to the original potentials 
\begin{equation}
    W_s=\bigl(m\kappa t^1_pt^2_pt^3_p\bigr)^-1W_0\qquad K=K_0+\log\left({\kappa t^1_pt^2_pt^3_p(u_p)^4}\right).
\end{equation}
The corresponding scalar potential is similarly rescaled $V=\Omega^{-2} V_0$ with $\Omega
^2=m^2\kappa t^1_pt^2_pt^3_p/(u_p)^4$. However, under the common rescaling
\begin{equation}
    V_0\rightarrow\Omega^{-2}V_0,\qquad g_{\mu\nu}\rightarrow\Omega^2g_{\mu\nu},\qquad\mathcal{T}\rightarrow\Omega^{-1}\mathcal{T},
\end{equation}
the action is overall rescaled as $S\rightarrow\Omega^2S$, and the equations of motion are preserved. From now on, we therefore work in the simple rescaled basis with $V,\,W_s$ and $K$, for establishing the vacua as well as for defining our D-brane tension later on.

In this simple basis, the vacua sits at 
\begin{equation}
    T^i=U=\ii.\label{eq:parentvacua}
\end{equation}
The advantage of this basis is that it can be defined for each skew-whiffed DGKT vacua, one simply has to pick the fluxes. The moduli are then entirely determined via $b_p^i=-m^i/m$, $\xi_p=-\widehat e_0/h$ and \eqref{eq:flux-scales}. 

We call the vacua with \eqref{eq:parentvacua} the \emph{parent vacua}, as it is the vacua in which we will embed some backreacting D-brane later on. Naturally, different vacua with different fluxes have different moduli in this basis. 

The parent vacua has
\begin{equation}
    V_p=-\frac{6}{25},\qquad L=\frac{5}{\sqrt{2}},
\end{equation}
with $L$ the AdS radius. This is true for both the supersymmetric and the non-supersymmetric vacua. 

\subparagraph{The quantization of the tachyonic mode} The mass spectrum around the parent vacua, calculated from its scalar potential, is
\begin{subequations}
\begin{alignat}{2}
 \mathfrak m^2L^2&=(18_{\times 3},70,10_{\times 3},88) \qquad &&s=1\label{eq:susymass}\\
    \mathfrak m^2L^2&=(18_{\times 3},70,40_{\times 3},-2) \qquad &&s=-1.\label{eq:masssw}
\end{alignat}
\end{subequations}
In the non-supersymmetric branch, there is a tachyonic axion $(\delta b^1,\delta b^2,\delta b^3,\delta\xi)
  \propto(-1,-1,-1,1)$, but its mass is above the BF bound, so the corresponding vacua is perturbatively stable, as discussed in \cite{Marchesano:2019hfb}. 

    From the AdS/CFT perspective, each massive mode is associated with a conformal operator of dimension $\Delta$ with $\mathfrak m^2L^2=\Delta(\Delta-3)$. Crucially, the tachyonic axion mode is the only mode to admit two positive conformal dimensions: $\Delta=1$ and $\Delta=2$.
    
    In the supersymmetric DGKT case, it was shown in \cite{Apers:2022tfm} that a complex structure moduli with the same tachyonic mass can only be associated with a $\Delta=2$ conformal operator, but the argument to rule out $\Delta=1$ relied on supersymmetry. 
    
    In the non-supersymmetric case, from the four-dimensional perspective, $\Delta=1$ and $\Delta=2$ correspond to two admissible quantizations, associated to two distinct boundary CFTs. They are called the alternative and standard quantization respectively \cite{Klebanov:1999tb,Quirant:2022fpn}. Near a $r\rightarrow\infty$ AdS boundary, the asymptotic behaviour of the corresponding scalar fluctuation is $\phi(r)=\alpha \mathrm{e}^{-r/L} +\beta \mathrm{e}^{-2r/L}+\cdots$. The quantizations basically differ in their holographic interpretation of which term corresponds to a source and to a vev, for the associated conformal operator. The source-free standard condition is $\alpha=0$, while the alternative one is $\beta=0$. 

    There are examples in the literature of string and M-theory constructions with tachyonic modes admitting standard or alternative quantization \cite{Freedman:2016yue,Apers:2022tfm}, but for the case at hand it is unclear at the moment whether or not both EFTs with both quantizations are compatible with a type IIA UV completion. 

    There have been two recent efforts to investigate the quantization of the tachyonic mode of skew-whiffed DGKT vacua worth mentioning. The first one builds upon the consistency of scalar cubic interactions to construct a criterion constraining the conformal dimensions of the scalar modes \cite{Bobev:2025yxp}. The second one considers false vacuum decay within a given flux sector, driven by the scalars \cite{Engelhardt:2026yzk}. While both constructions \emph{could} in principle distinguish between standard and alternative quantizations, it is remarkable that both quantizations behaved the same way with respect to both approaches. 

    In contrast with these results, we will see that the domain-wall dynamics are sensitive to the question of quantization, which will distinguish the non-perturbative physics of vacua in both quantizations dramatically. We will come back to this issue at length.
\subsection{The D6 domain-wall and the daughter vacua}

The non-supersymmetric skew-whiffed DGKT vacua share many properties with their supersymmetric counterpart. This holds for their non-perturbative behaviour as well. Indeed, in the absence of space-filling D6-branes, no domain-wall mediated vacuum decays were found yet\footnote{In the presence of space-filling D6 branes, these can terminate on D8 domain-walls and the resulting bound state has been shown to destabilise skew-whiffed DGKT vacua \cite{Marchesano:2021ycx}.}. Moreover, the D4 and D6 AdS$_4$ domain-walls, wrapping two- and four-cycles respectively, have been shown to be extremal, just as their BPS cousins. Remarkably, their extremality holds at low $g_s$ order of orientifold localisation \cite{Marchesano:2021ycx}.

    However, these remarkable features are true in the probe approximation. We investigate whether or not they hold when coupling the branes with gravity and the appropriate moduli.

    \subparagraph{The D6-brane setup} We focus on the case of a single domain-wall D6-brane, wrapping the following four-cycle $S$ in the internal geometry
    \begin{equation}\label{eq:cycle}
  S=\{z^1=\text{cst}\}\times T^2_2\times T^2_3,
  \qquad [S]=[\text{PD}(\omega_1)],
\end{equation}
and with worldvolume flux
\begin{equation}\label{eq:wvflux}
 \mathcal F=\mathcal F_0^2\omega_2+\mathcal F_0^3\omega_3,
 \qquad \mathcal F_0^i=b_0^i+f_0^i,\quad i=2,3.
\end{equation}
The $f_0^i$ are the worldvolume field-strengths on each torus. They are everywhere constant, while the axions $b^i_0$ can evolve radially. Recall that the index zero denotes the unshifted unrescaled basis.

The NS flux has legs on the three tori, so there is no Freed--Witten obstruction.
The orbifold and orientifold images of $S$ are parallel
four-tori at different points $c'$:  for generic $c$, the D6 avoids the O6 locus and orbifold fixed points.

The presence of the NS flux presumably lifts the position moduli $c$, and the Wilson line modes leave both the fluxes an the tension invariant. These open string modes therefore appear to be safe, although it would be nice to have a more systematic approach\footnote{See \cite{Shiu:2023bay} for a discussion of some open-string modes in a similar context.}.

It was shown in \cite{Marchesano:2022rpr} that the D6 is extremal only if the following calibration-like condition is satisfied
\begin{equation}\label{eq:calibration}
  \mathcal F\wedge\mathcal F=\left.J\wedge J\right|_S.
\end{equation}
This was established in the probe regime. Here, we only impose this condition \emph{at the parent vacua}, which for us reads $\cF_p^2\cF_p^3=t^2_pt^3_p$, while allowing it to be violated or not everywhere else. We are interested in knowing how the coupling of such a ``calibrated'' D6-brane with scalars and gravity affects its extremality. We therefore focus on D6-branes satisfying this condition from now on.

Crossing such a D6 brane yields the following flux jump
\begin{equation}\label{eq:fluxjumps}
 \Delta m^1=1,\quad
 \Delta e_2=\kappa  f_0^3,\quad
 \Delta e_3=\kappa  f_0^2,\quad
 \Delta e_0=\kappa  f_0^2f_0^3.
\end{equation}
Since our domain-wall is neither a D8- nor an NS5- brane, we also have $\Delta m=\Delta h=0$. The O6 tadpole is therefore not altered across the brane.

We introduce the three parameters
\begin{equation}\label{eq:parameters}
 \eps=\frac{1}{|m|\,t^1_p},\qquad
 \lambda=\frac{\cF^2_{p}}{t^2_p},\qquad
 \mu=\frac{\cF^3_{p}}{t^3_p}.
\end{equation}
With these, the calibration-like condition \eqref{eq:calibration} becomes 
$\lambda\mu=1$. Dimensionally reducing the standard DBI action for a D6-brane, $S_{\rm DBI}
=-\mu_6\int_{\Sigma_3\times S}
e^{-\Phi}\sqrt{-\det(P[g_s]+\mathcal F)}$, yields the four-dimensional tension
\begin{equation}
    \cT=2e^{K/2}\eps|\lambda+T^2||\mu+T^3|,
\end{equation}
in the parent basis introduced in \ref{sec:basis}.

Even if the membrane is not supersymmetric, its tension agrees with the standard supersymmetric membrane expression $\cT=2e^{K/2}|\Delta W|$. Indeed, the change in superpotential corresponding to the flux jump \eqref{eq:fluxjumps} is
\begin{equation}
    \Delta W\equiv W_+-W_-=-\eps(\lambda+T^2)(\mu+T^3),\label{eq:superpotentialgap}
\end{equation}
reproducing the above result. All in all this is not surprising, given that both DGKT types of vacua are solutions to the same underlying EFT. But it is interesting to note that as a membrane in the four-dimensional EFT, our D6-brane satisfies the general no-force identity \eqref{eq:noforce}.

\subparagraph{The daughter vacua across the brane}
The scalar potential has a critical point on the other side of the calibrated D6-brane, that we can express in the parent basis introducing
\begin{equation}\label{eq:x2x3}
 x_2=1-\frac{5\eps}{3\lambda},\qquad
 x_3=1-\frac{5\eps\lambda}{3}.
\end{equation}
These must be positive to remain on the $s=-1$ branch. The values for the moduli at the critical point are
\begin{align}
 b^1_{\text{d}}&=-\eps, & b^2_{\text{d}}=b^3_{\text{d}}&=0,
     &\xi_{\text{d}}&=\eps,\label{eq:daughterax}\\
 t^1_{\text{d}}&=u_{\text{d}}=\sqrt{x_2x_3},
 &t^2_{\text{d}}&=\sqrt{x_3/x_2}, &t^3_{\text{d}}&=\sqrt{x_2/x_3}.\label{eq:daughtersax}
\end{align}
Recall that the parent-shift constants are held fixed even though the daughter has different fluxes. This is why the daughter vacua has some non-vanishing axions.
Its vacuum energy is
\begin{equation}\label{eq:daughterenergy}
 V_d=-\frac6{25}(x_2x_3)^{-3/2}.
\end{equation}
The two possible signs of $\lambda$ encode the alignment between the parent K\'ahler moduli and the worldvolume flux. Requiring the daughter vacua to be less energetic than the parent $V_d<V_p$ selects the $\lambda>0$ branch. 

It is interesting to note that at the daughter vacua, the D6-brane remains calibrated, just as it is at the parent vacua
$\cF^2_\text{d}\cF^3_\text{d}=t^2_\text{d}t^3_\text{d}$. That is because the axions $b^{2,3}$ are constant across the brane, and the product $t^2t^3$ is preserved.

We now have parent-daughter pairs available for any flux choice, covering all skew-whiffed DGKT vacua on $\mathcal{M}_6$, without space-filling D6-branes and complex structure moduli. The remaining question is the nature of the D6 domain-wall interpolating between them: does it remain extremal?
\section{The planar wall in standard quantization}\label{sec:walls}
We investigate planar solutions to the Einstein-scalar-membrane system \eqref{eq:planareq}--\eqref{eq:planarisrael} for the skew-whiffed DGKT four-dimensional EFT. The membrane is the domain-wall resulting from the compactification of the D6-brane on $S$. We focus on the class of vacua without space-filling D6-branes and complex-structure moduli.
\subsection{Crossing a planar vs a finite-radius wall in the DGKT EFT}
We first investigate what it entails to cross a planar or a finite-radius backreacting wall in the skew-whiffed DGKT EFT without space-filling D6 branes. 

As argued in section \ref{sec:general}, the only way to directly reach the daughter vacua in the interior of a finite-radius instanton is if the scalar profile is everywhere constant at the vacuum values in the interior. We also demonstrated in appendix \ref{app:noforce} that dressing a membrane with only exterior scalars does not affect the probe radius equilibrium condition, provided the membrane satisfies the no-force identity \eqref{eq:noforce}. 

    The probe membranes resulting from the compactification of D$p$-branes are at most extremal in the skew-whiffed DGKT vacua \cite{Marchesano:2021ycx,Marchesano:2022rpr}, and they satisfy the no-force identity \eqref{eq:noforce}\footnote{This is guaranteed by the fact that their tensions all satisfy the appropriate supersymmetric expression $\cT=2e^{K/2}|\Delta W|$}. Switching on gravitational backreaction and exterior scalar dressing therefore cannot alter their extremality status: no tunnelling to a constant vacua interior can be mediated by these charged membranes, no corresponding finite-radius instanton solutions exist. Instead, if backreaction makes some charged instanton finite-radius, it must have non-vacuum regular interior scalar profile.


Beyond the membrane nucleation, one can then wonder about the subsequent Lorentzian evolution of the membrane's interior: could the scalars eventually reach an AdS vacua? In the smooth instanton case, the evolving scalar configuration generically leads to a big crunch singularity \cite{Ghosh:2021lua}. Since the membrane does not modify the local evolution equations in the bubble interior, we expect the evolution ensuing the nucleation to behave similarly\footnote{As discussed in \cite{Ghosh:2021lua}, fine-tuned exceptional non-singular evolutions are possible.}.  

All in all, vacuum decay between skew-whiffed DGKT parent and daughter vacua without space-filling D6 branes and mediated by D$p$-branes appear to be impossible. 

The only remaining possibilities to have skew-whiffed DGKT parent and daughter vacua interpolating through a backreacting D$p$-brane is for the corresponding membrane to be planar. We investigate this possibility in what follows. 
\subsection{The D6 planar wall}
We consider the parent-daughter pair of vacua introduced in section \ref{sec:DGKT}, and construct their interpolation through the D6-brane wrapping $S$.

A simple starting point is the following one-dimensional curve in the eight-dimensional scalar manifold
\begin{equation}
 T^1=T^2=T^3=ie^{i\psi(r)},
 \qquad
 U=ie^{-i\psi(r)}.
 \label{eq:unit-circle}
\end{equation}
It preserves $|T^i|=|U|=1.$ This curve reaches the parent vacua \eqref{eq:parentvacua} at $\psi=0$. The bulk equations \eqref{eq:planareq} along the curve reduce to
\begin{subequations}
 \begin{align}\label{eq:parent-flow}
 \psi'&=-\frac{2}{L}\sin\psi\cos^{-5/2}\psi,\\
 A'&=\frac{1}{L}\cos^{-7/2}\psi.\label{eq:parent-flow2}
 \end{align}
 \end{subequations}
 This curve has a remarkable feature: it can be glued, via a planar wall, to the daughter vacua into a complete solution of the Einstein-scalar-membrane system. The curve therefore provides the exterior configuration.

 Since we solve the system numerically, let us take a brief detour and discuss the situation for the scalars. Recall that the mass eigenvalues obey $\mathfrak m^2L^2=\Delta(\Delta-3)$. Near the boundaries, each scalar mass eigenmode behaves as
\begin{equation}
\delta\phi^I=\alpha_I e^{-\Delta_I^-r/L}
+\beta_I e^{-\Delta_I^+r/L},\label{eq:asymptot}
\end{equation}
with $\Delta_I^\pm=\frac32\pm\sqrt{\frac94+\mathfrak{m}_I^2L^2},$ and $I=1,...,8$ the index of the mass eigenbasis. The first seven modes in \eqref{eq:masssw} are massive, and they must respect $\alpha_i=0$ $(\beta_i=0)$, $i=1,...,7$, in order for their fluctuations to vanish at the parent (daughter) boundary. The tachyonic mode however has both $\Delta_T^\pm$ positive, so only the daughter side fluctuations require $\alpha_T=\beta_T=0$. We therefore have $9+7+8+8=32$ conditions: the first two contributions are the asymptotic scalar conditions on the daughter and parent side respectively, while the last two are the continuity and junction conditions \eqref{eq:scalarjunction}. They potentially determine the 32 degrees of freedom of the scalars and their derivatives on both sides of the membrane. In practice, we solve the scalar system numerically, together with the metric continuity and Israel condition. We use a single-shooting method with Newton iteration, taking the seven daughter-side amplitudes $\alpha_i$ as shooting parameters, initializing them to zero. We find that the one-dimensional curve \eqref{eq:unit-circle} indeed successfully describes the exterior scalar configuration, and that there is a planar wall located at\footnote{This result can be found analytically in the regime where the flux jump is small compared to the background fluxes; that is the small $\eps$ expansion. In this regime the bulk scalar equations become independent linear equations, and the scalar profiles then satisfy \eqref{eq:asymptot} everywhere, not just asymptotically. Our non-linear numerical calculation for $(\lambda,\eps)=(1,0.02),\ (1,0.08),\ (2,0.04),\ (0.5,0.04)$ showed that the linear analytical result holds to all orders in $\eps$ to machine precision.}
\begin{equation}
    \sin\psi_w=\frac{5\eps}{7},
\end{equation}
and its tension is $\mathcal T(\psi_w)=
\frac{\epsilon}{\sqrt2}
\left(\lambda+\lambda^{-1}-\frac{10}{7}\epsilon\right)\left(1-\frac{25}{49}\epsilon^2\right)^{-7/4}.$
 Beyond the remarkable simplicity of the exterior scalar profile, the curve \eqref{eq:unit-circle} teaches us something essential about the tachyonic mode quantization in the parent vacua. Expanding about the parent vacua for small $\psi$, we have
\begin{align}
b^i=-\psi+O(\psi^3),\qquad
\xi=\psi+O(\psi^3),\qquad t^i=u=1+O(\psi^2).
\end{align} 
At linear order, only the axions fluctuate, with $(\delta b^1,\delta b^2,\delta b^3,\delta\xi)=\psi(-1,-1,-1,1)$. This is precisely the tachyonic mass eigenvector, so $\psi$ encodes the asymptotic tachyonic fluctuations. We can determine cleanly its asymptotic behaviour from the curve's dynamics. Dividing the two equations in \eqref{eq:parent-flow} and integrating yields
 \begin{equation}
 \tan\psi=c\,  e^{-2A}\label{eq:tanpsi}
\end{equation}
along the curve. Moreover, \eqref{eq:parent-flow2} leads to $A'\rightarrow1/L$ as we approach the parent boundary. We therefore have 
\begin{equation}
 \psi=c\, e^{-2r/L}+O\left(e^{-6r/L}\right)+\cdots\label{eq:falloff}
\end{equation}
at large radius $r$. We can read off the tachyonic mode quantization from this expression: the tachyon has $\Delta^+_T=2$, $\Delta^-_T=1$. Given that the $\text{e}^{-r/L}$ falloff is absent from \eqref{eq:falloff}, the asymptotic fluctuations \eqref{eq:asymptot} teach us that $\alpha_T=0$. 

The natural planar wall solution we found between two skew-whiffed DGKT vacua only admits a parent vacua satisfying standard quantization.

There is a very similar planar wall in the supersymmetric DGKT vacua EFT. There is also an appropriate one-dimensional scalar curve
\begin{align}
T^1=\frac85\sin\psi+i\cos\psi,\qquad
T^2=T^3=ie^{i\psi},\qquad
U=-\frac25\sin\psi+i\cos\psi,
\end{align}
for which the exterior bulk equations reduce to
\begin{subequations}\label{eq:bulksusycurve}
\begin{align}
\psi'&=-\frac5L\sin\psi\cos^{-5/2}\psi,\\
A'&=\frac1L\left(1+\frac32\sin^2\psi\right)
\cos^{-7/2}\psi.
\end{align}
\end{subequations}
This curve can similarly be glued to a daughter supersymmetric DGKT vacua via a planar wall, numerically found to be located at\footnote{The sign of the difference in superpotential flips its sign compared to the skew-whiffed case \eqref{eq:superpotentialgap}, and the supersymmetric daughter vacua is at
\begin{align}
T_d^1=\epsilon+i\sqrt{x_2x_3},\quad
T_d^2=i\sqrt{x_3/x_2},\quad
T_d^3=i\sqrt{x_2/x_3},\quad
U_d=-\frac{\epsilon}{4}+i\sqrt{x_2x_3}.
\end{align}
The wall location is similarly found analytically at first order in $\eps$ and confirmed numerically to all orders.}
\begin{equation}
    \sin\psi_w=\frac5{13}\epsilon.
\end{equation}
There is no tachyonic mode in the supersymmetric case \eqref{eq:susymass}, the curve is now tangent to an axionic mass eigenmode with $\mathfrak m^2L^2=10$ and $\Delta^+=5$. This is consistent with the asymptotic behaviour $\psi\sim e^{-5r/L}$, derived from the bulk equations \eqref{eq:bulksusycurve}. 

It is rather intriguing that the exterior scalar profile appears to be more symmetric in the non-supersymmetric case than in its supersymmetric counterpart.
\section{The finite-radius wall in alternative Quantization}\label{sec:finite}
We now focus on the finite-radius wall possibility. As we argued in the previous section, a membrane in the skew-whiffed DGKT EFT cannot interpolate between two vacua. We thus impose only regularity \eqref{eq:origin} at the centre of the instanton.
\subsection{Finite-radius walls and quantization}
We begin by an investigation of the quantization of parent vacua admitting finite-radius instantons.

Define on both sides of the wall 
\begin{equation}\label{eq:hdef}
 h_\pm^2=\frac13\left[
 \frac12G_{ab}\phi^{a\prime}\phi^{b\prime}-V_\pm(\phi)
 \right]_{\Sigma},
 \qquad h_\pm\geq0.
\end{equation}
The Euclidean Israel junction condition \eqref{eq:bubbleisrael} reads\footnote{This expression selects the positive branch of the Einstein equation \eqref{eq:O4constraint}, $
\frac{a'}{a}=\pm\sqrt{a^{-2}+h^2},$ which is the only one compatible with external AdS asymptotics.} $\sqrt{R^{-2}+h_-^2}-\sqrt{R^{-2}+h_+^2} =\frac{\cT}{2}$. We introduce the Israel mismatch, a quantity measuring the departure from a $R\rightarrow\infty$ planar wall
\begin{equation}\label{eq:Fdef}
 F= h_--h_+-\frac{\cT}{2}.
\end{equation}
The Israel condition, together with the positivity of the tension $\cT$ implies $h_->h_+$. Massaging the Israel condition, this in turns implies $F\geq0$, vanishing for a planar wall. The positivity of the Israel mismatch turns out to be a useful tool, as it is not automatically compatible with both quantizations, as we discuss shortly.

We first approach the finite-radius instanton problem analytically, in the regime where the flux jump is small compared to the background fluxes; that is the small $\eps$ expansion. Conveniently, the small $\eps$ regime coincides with the large volume limit, where the stringy and quantum corrections are well controlled, and that separates the scales. This is the celebrated sweet spot regime of DGKT. In this regime the bulk scalar equations \eqref{eq:O4scalar} become independent linear equations: each mass eigenmode around the corresponding critical point must satisfy
\begin{equation}
    \phi_I''+\frac{3}{L}\coth(\rho/L)\phi_I'-\mathfrak{m}_I^2\phi_I=0.
\end{equation}
For the tachyonic mode, a regular interior solution is 
\begin{equation}
\phi_{T,-}=d_T+
\frac{2C}{1+\cosh(\rho/L)},
\qquad d_T=\frac{5\epsilon}{\sqrt{14}}.
\end{equation}
The quantity $d_T$ encodes the tachyonic displacement of the daughter vacua with respect to the parent tachyon\footnote{The axionic displacement of the daughter vacua is $
\phi_d-\phi_p
=\epsilon(-1,\, 0,\,0,\,1)$. Introducing the normalised tachyonic parent mode $e_T=\sqrt{\frac27}(-1,\, -1,\,-1,\,1)$, $d_T$ is the projection of the daughter displacement onto this parent tachyonic mode $
d_T=e_T^I G_{IJ}(\phi_d^J-\phi_p^J)
=\frac{5\epsilon}{\sqrt{14}}.$ $G_{IJ}$ is evaluated at the parent vacua.}. Then, $C$ quantifies the departure of the tachyon from the daughter vacuum value, at the centre of the instanton. Its parametric dependence in $\eps$ will depend on the specific quantization we consider, we therefore keep track of the factors of $C$ generally in the large volume expansions.

Solving the corresponding scalar equations for all mass modes, including scalar continuity and derivative jumps, and plugging them into the Israel mismatch yields
\begin{align}
F=\eps C\, \mathcal B(X)-\eps^2\mathcal C_\lambda(X)
+O(\epsilon^3,\epsilon^2C,\epsilon C^2),
\end{align}
with $X=a(\rho)/L$ the free dimensionless radius, in AdS radius unit, and $\mathcal B$, $\mathcal C_\lambda$ two positive functions\footnote{We have
\begin{equation*}
    \mathcal B(X)=\frac{2\sqrt7}{21}\frac{2+2\sqrt{1+X^2}-X} {\left(1+\sqrt{1+X^2}\right)^2}
\end{equation*}
and \begin{equation*}
C_\lambda(X)=\frac 1{6L}\bigg(
\frac{25}{12}
\left[
\frac52(\lambda+\lambda^{-1})^2
+(\lambda-\lambda^{-1})^2
\right]\mathcal A_3(X)
+\frac{25}{7}\mathcal A_5(X)
\bigg),
\end{equation*} with $\mathcal A_k$ positive functions. Their large radius behaviour is
$\mathcal A_k(X)
=\frac{3k}{2(2k+1)X^2}
+\mathcal O((X)^{-4})$.}. The positivity of the Israel mismatch therefore imposes $C>0$. This constrains the quantization of the tachyonic mode: the exterior tachyonic mode is\footnote{To make the connexion with the exponential drop-off discussed earlier in the text, this expression is equivalent to 
\begin{equation*}
\phi_{T,+}=
\frac{
2\alpha e^{-\rho/L}(1+e^{-2\rho/L})
+4\beta e^{-2\rho/L}
}{
(1-e^{-2\rho/L})^2
}.
\end{equation*}}
\begin{equation}
\phi_{T,+}(x)=
\frac{\alpha\sqrt{1+X^2}+\beta}{X^2}.
\end{equation}
Differentiating this scalar profile and using the scalar junction condition \eqref{eq:bubbleisrael} yields
\begin{subequations}\label{eq:ab}
\begin{align}
\alpha&=2C+2d_T\left(\sqrt{1+X^2}-X\right),\label{eq:alphafinite}\\
\beta&=-2C+2d_T\left(X\sqrt{1+X^2}-\frac{X^2}{2}-1\right).\label{eq:betafinite}
\end{align}
\end{subequations}
For finite-radius walls, both terms on the right-hand side of \eqref{eq:alphafinite} are strictly positive. A finite-radius instanton solution is therefore incompatible with standard quantization  $\alpha=0$ within a large volume skew-whiffed DGKT vacua .

\begin{figure}[ht!]
\begin{center}
    \includegraphics[width=1\linewidth]{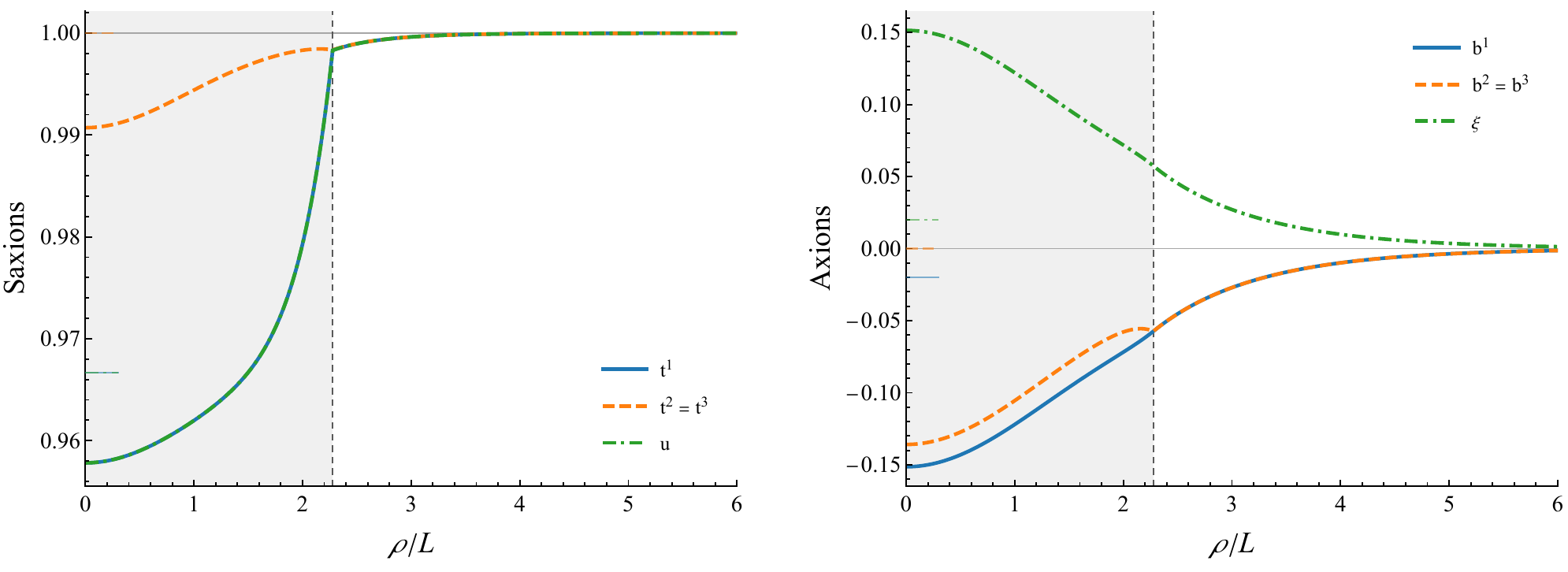}
    \caption{Saxionic and axionic profiles interpolating between a parent skew-whiffed DGKT vacua in source-free alternative quantization $\beta=0$ and a regular non-vacuum interior via an instanton of radius $X_\ast\simeq5.21\,$. The grey region is the interior of the instanton, located at the grey dashed line. The horizontal line segments near $\rho/L=0$ indicate the daughter vacua scalar values. The flux choice is $(\lambda,\, \eps)=(1,\, 0.02)\,$.} \label{fig:scalarprofiles}
\end{center}
   
\end{figure}

In contrast with this, \eqref{eq:betafinite} allows for finite-radius instanton solutions within skew-whiffed DGKT vacua in alternative quantization $\beta=0$, with $0<C=d_T\left(X\sqrt{1+X^2}-\frac{X^2}{2}-1\right)$. However, the right-hand side function is only positive if 
\begin{equation}
    \left(\frac{4}{3}\right)^{\frac{1}{4}}<X,
\end{equation}
which gives a lower bound on the allowed instanton radius for vacua in alternative quantization. The situation at low order in $\eps$ is pretty clear. To fully characterise the wall, we can now impose the Israel junction condition to evaluate the finite-radius instanton. In the small $\eps$ limit, it gives
\begin{equation}
X_\ast\simeq
\left(
\frac{21(\lambda+\lambda^{-1})}{20\eps}
\right)^{1/3}.
\end{equation}
In the alternative quantization, this therefore corresponds to the large radius limit. For example, for the flux choice $(\lambda,\, \eps)=(1,\, 0.02)$, the approximation sets the wall radius at $X_\ast\simeq4.72\, $. The full non-linear numerical calculation, beyond the small $\eps$ approximation, instead gives $X_\ast\simeq5.21\,$. We use a collocation method with damped Newton iterations. We consider the analytical one-dimensional planar exterior profile \eqref{eq:unit-circle} together with a tachyonic deformation as initial seeds for the scalars. The initial gravitational seeds are simply pure AdS. The corresponding scalar profiles are displayed in Figure \ref{fig:scalarprofiles}.

\subsection{Finite-radius walls with mixed boundary conditions}
We can relax the alternative quantization condition $\beta=0$  and consider finite-radius walls with mixed boundary conditions. However, the physical interpretation of the skew-whiffed DGKT EFT with mixed boundary conditions is less clear. It would correspond to supplementing the corresponding boundary CFT with a multi-trace deformation \cite{Hertog:2004ns}. This generically breaks conformal invariance, and the question of UV-completing the resulting EFT is obscure.

We focus on the double- and triple-trace boundary conditions
\begin{equation}
\beta=f_1\alpha,\qquad\beta=f_2\alpha^2.\label{eq:doubletriple}
\end{equation}
These are respectively associated with adding a $\delta S_\text{CFT}\propto\int f_1\mathcal{O}^2$ and a $\int f_2\mathcal{O}^3$ deformation to the boundary theory, with $\mathcal{O}$ the dimension-one operator associated with our tachyon in alternative quantization. The deformation associated with the double-trace boundary conditions is relevant, it breaks conformal invariance and hence the bulk asymptotic AdS symmetry. The triple-trace deformation however is classically marginal, it preserves both the conformal invariance of the boundary theory and the bulk asymptotic AdS symmetry. 

For clarity we restrict our discussion to the large volume regime, hence the large radius/small $\eps$ regime\footnote{In alternative quantization, with or without source, the large radius and small epsilon regime are the same, as $X\sim\eps^{-1/3}$. In standard quantization however they are different limits.}. Similar results can be achieved numerically. 

We further investigate the linearised solution of the previous subsection, now constraining neither $\alpha$ nor $\beta$. We have a full finite-radius wall solution once we impose the Israel condition, which gives $
C\simeq\frac{21(\lambda+\lambda^{-1})}
{8\sqrt{14}X}$. Introducing $A=\frac{4\sqrt{14}}{21(\lambda+\lambda^{-1})}$ and $
X_0=\left(\frac{21(\lambda+\lambda^{-1})}
{20\epsilon}\right)^{1/3}$, from \eqref{eq:ab} we therefore have 
$\alpha\simeq
\frac{1}{AX},$
and $\beta\simeq
d_TX^2
-\frac{1}{AX}.$ This yields
\begin{equation}
f_1\simeq\left(\frac{X}{X_0}\right)^3-1,
\qquad f_2\simeq A\, X\left(\left(\frac{X}{X_0}\right)^3-1\right).\label{eq:f1f2X}
\end{equation}
At $X=X_0$, we recover our $\beta=0$ alternative quantization wall. 
\begin{figure}[ht]
\centering
	\begin{minipage}[c]{0.49\textwidth}
	    \centering
	    \includegraphics[width=\textwidth]{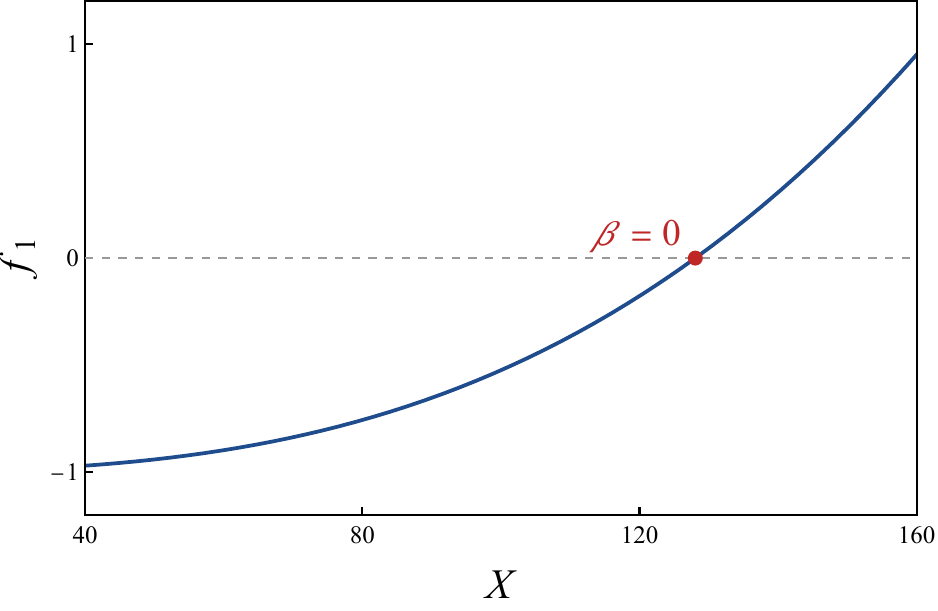}
	\end{minipage}
	\hfill
	\begin{minipage}[c]{0.49\textwidth}
	    \centering
	    \includegraphics[width=\textwidth]{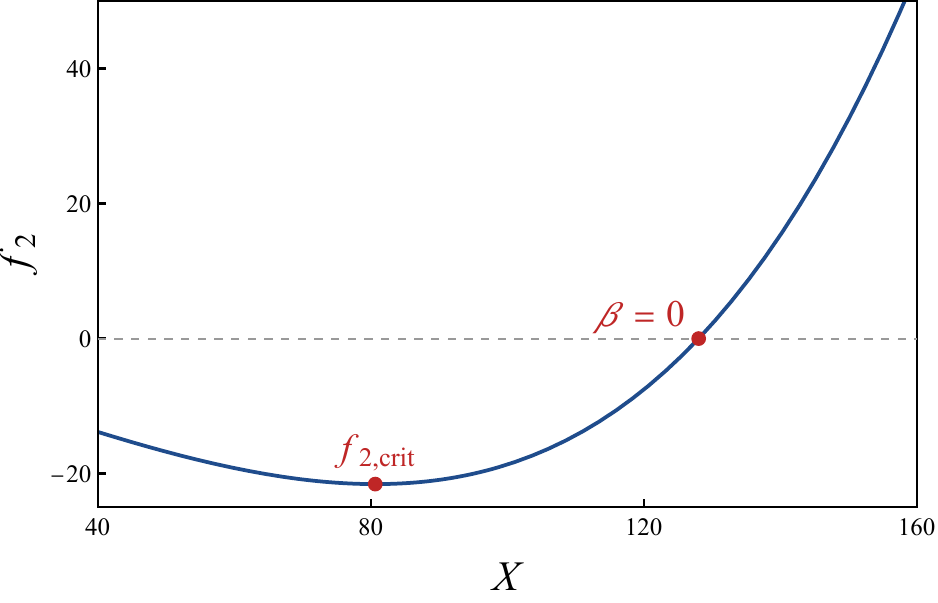}
	\end{minipage}
    \caption{The double-trace (left) and triple-trace (right) couplings of finite-radius skew-whiffed DGKT instantons with radii $X$, in alternative quantization and in the large volume limit. The flux choice is $(\lambda,\, \eps)=(1,\, 10^{-6})$.}
    \label{fig:plot}
\end{figure}
As can be seen from figure \ref{fig:plot}, the triple-trace coupling has a critical point. The $f_2\in\left[f_{2,\text{crit}},0\,\right[$ region admits two instanton solutions with different radii.

The branches approaching the critical point from the left and the right correspond to physically different instantons, as we discuss in what follows.
\subsection{The saddle instantons}
We investigate the stability property of our finite-radius instantons. Coleman de Luccia teaches us that they must have exactly one negative mode to be proper vacuum decay mediating membranes \cite{Coleman:1980aw}.

We start by discussing the holographic counterterms in $S_\text{ct}$ to the the Einstein-scalar-membrane action \eqref{eq:effL}. They read
\begin{equation}
   S_\text{ct}= \int_{\partial\mathcal M}\dd^3y\sqrt\gamma\left(
 \frac{2}{L}+L\frac{\mathcal{R}(\gamma)}{2}+\frac {1}{2L}\phi_T^2\right)\label{eq:boundaryS}
\end{equation}
for the Euclidean action. $\mathcal{R}$ is the intrinsic curvature of the induced metric $\gamma$. The first two terms cancel the leading and sub-leading, volume and curvature divergences at the boundary. The tachyonic mode approaches zero too slowly near the AdS boundary: it would produce a divergent action, if it wasn't for the last term in \eqref{eq:boundaryS}.
The tachyonic scalar variation of the total action, for which we reinstate the Planck mass factor, then yields
\begin{equation}
 \delta S_E=-2\pi^2L^2M_P^2\,\beta\,\delta\alpha
 \label{eq:variation}
\end{equation}
for a solution to the bulk equation. Standard and alternative quantizations are proper boundary conditions associated to this action: in the standard case, one fixes $\alpha$ at the boundary and the action variation vanishes\footnote{If the AdS theory has no source, $\delta\alpha=\alpha=0$.}. In the alternative case, without sources we have $\beta=0$, the action variation vanishes all the same.

As it is, the action \eqref{eq:effL} with counterterms \eqref{eq:boundaryS} is therefore not compatible with mixed boundary conditions. We will discuss how to supplement the action with the appropriate boundary terms to treat these more general boundary conditions shortly.

\subparagraph{The standard and alternative source-free off-shell action}
In what follows we consider the following bounce action to investigate the nature of our finite-radius instanton
\begin{equation}
 s\equiv(2\pi^2)^{-1}L^{-2} M_P^{-2}\bigl(S_E-S_{\text{AdS}}\bigr),
 \qquad S_{\text{AdS}}=4\pi^2L^2.
 \label{eq:sdef}
\end{equation}
The bounce measures the cost of tunnelling via an instanton against simply staying in the membrane-free parent vacua.

We consider the bounce action partially off-shell: we consider the bulk equations to be satisfied, together with the scalar junction conditions, but not the Israel junction condition. We also don't constrain the quantization. The bounce variation is therefore
\begin{equation}  
\delta s=\Pi_X\delta X-\beta\delta\alpha.
\end{equation}
The first term encodes the violation of the junction condition: $\Pi_X$ vanishes when it is satisfied. The second term comes from the boundary variation \eqref{eq:variation}. Then we have $\frac{\partial s}{\partial\alpha}=-\beta$ and $\beta=D(X)-\alpha$ from \eqref{eq:ab} with $D(X)=2d_T((1+X)\sqrt{1+X^2}-X^2/2-X-1)$. We therefore integrate $s$ to
\begin{equation}
s(\alpha,X)=
\frac12\alpha^2-\alpha D(X)+s(0,X).
\end{equation}
At large radius\footnote{In this limit $D(X)\simeq d_TX^2$.}, the radial variation of the partially off-shell action identifies:
\begin{equation}
    s(0,X)\simeq\frac{2d_T}{A}X.
\end{equation}
As a cross-check, the stationary points of this off-shell action should be the alternative source-free Israel-satisfying finite-radius walls
\begin{alignat}{2}
\frac{\partial s}{\partial\alpha}&=\alpha-D(X)=-\beta,\qquad\quad\frac{\partial s}{\partial\alpha}&&=0\Rightarrow\beta=0\\
\frac{\partial s}{\partial X}&=-\alpha D'(X)+\frac{2d_T}{A},\qquad\frac{\partial s}{\partial X}&&=0\Rightarrow \alpha=\frac{1}{AX}\, .
\end{alignat}
The expression for $\alpha$ is indeed the one we got above \eqref{eq:f1f2X} upon imposing the Israel condition.
\subparagraph{The double-trace off-shell action}
We can now accommodate our off-shell action with the appropriate boundary terms compatible with the double-trace boundary conditions. If we take 
\begin{equation}
    s_{f_1}(\alpha,X)=
\frac12\alpha^2-\alpha d_TX^2+\frac{2d_T}{A}X+\frac {f_1}{2} \alpha^2,
\end{equation}
the critical point of this large radius action satisfies the double-trace condition \eqref{eq:doubletriple}. A straightforward calculation of the determinant of its Hessian gives
\begin{equation}
\det\text{Hess}\,(s_{f_1})=-6d_T^2X^2<0
\end{equation}
after imposing the double-trace stationarity conditions. The double-trace finite-radius instantons are therefore saddles of this two-dimensional off-shell ansatz, including the $\beta=0$ instanton. This makes them eligible candidates for being promoted to full vacuum decay-mediating membranes, although the full set of off-shell fluctuations should be considered to reach a definitive conclusion.
\subparagraph{The triple-trace off-shell action}
Similarly, the appropriate off-shell action for the triple-trace boundary conditions is
\begin{equation}
     s_{f_2}(\alpha,X)=
\frac12\alpha^2-\alpha d_TX^2+\frac{2d_T}{A}X+\frac {f_2}{3} \alpha^3.
\end{equation}
The determinant of its Hessian is
    \begin{equation}
\det\text{Hess}\,(s_{f_2})=\frac{2d_T}{AX}
\left[1-4\left(\frac{X}{X_0}\right)^3\right].
\end{equation}
This determinant vanishes at $X_\text{crit}$ with
\begin{equation}
X_{\rm crit}=\frac{X_0}{4^{1/3}},\qquad f_{2,\mathrm{crit}}
=-\frac{3AX_0}{4^{4/3}}.
\end{equation}
This is precisely the critical point of $f_2$ as a function of the instanton radius, depicted in Figure \ref{fig:plot}. Above this radius, the instantons are saddles of our two-dimensional off-shell ansatz, and therefore vacuum decay-mediating membrane candidates, including the $\beta=0$ instanton. At this critical radius, the instanton develops a flat direction. Below this radius, both fluctuation directions are negative, and the interpretation of these instantons is unclear. 

It is interesting that the instantons in double- and triple-trace boundary conditions behave so differently. It is even more interesting that for a given value of the triple-trace coupling in $f_2\in\left[f_{2,\text{crit}},0\,\right[$, the skew-whiffed DGKT EFT admits two distinct finite-radius instantons, with distinct radii, and distinct condensates for the boundary operator associated with the tachyon. This happens even though these distinct instantons share the same theory, parent vacua, membrane charge and the same holographic boundary condition.

\section{Discussion --- Is the D6-free skew-whiffed DGKT vacua stable?}
In this paper, we discussed the general dynamics of backreacting domain-walls in AdS$_4$, before focusing on the investigation of specific membranes in the four-dimensional non-supersymmetric DGKT EFT. These are D6-branes compactified on internal four-cycles. They are embedded in skew-whiffed DGKT vacua free from the presence of space-filling D6-branes\footnote{When space-filling D6-branes are present, some magnetised D8-branes ending on the D6's have been found to mediate the decay of the vacua in which they are embedded \cite{Marchesano:2021ycx,Marchesano:2022rpr}.} and containing a tachyonic $\mathfrak m^2L^2=-2$ mode. From a four-dimensional perspective, there are two possible quantizations for this mode, corresponding to the two possible holographic interpretations of which exponential fall-off encodes the source and which one encodes the condensate of the boundary operator dual to the tachyon. 

The main result of this paper is that the quantization of this tachyon influences the dynamics of the domain-walls. In the probe approximation, these domain-walls are extremal. When coupled to gravity and the EFT scalars, the extremality of the membrane is preserved in the source-free standard quantization but spoiled in source-free alternative quantization. For the latter, the resulting backreacted membrane is a finite-radius instanton. It is a saddle in a two-dimensional off-shell ansatz, making it a reasonable candidate to mediate vacuum decay. 

We also found finite-radius instantons for double- and triple-trace boundary conditions in alternative quantization. Remarkably, for some values of the triple-trace coupling, we were able to find two distinct instantons with different radii, even though they share the same EFT, parent vacua, membrane
charge and holographic boundary condition. Only one member of each instanton pair is a saddle of our two-dimensional off-shell ansatz, the other is a maximum, obscuring its physical interpretation.

In light of these results, it appears that only the source-free standard quantized D6-free skew-whiffed DGKT vacua is protected against these backreacted domain-walls. Speculatively, this might hint at the fact that type IIA UV-completion favours the source-free standard quantization  for the tachyon.

Other departures from the extremal probe regime have been considered for DGKT vacua, for example, in the supersymmetric vacua, the quantum corrections have been shown to render the D4 domain-wall more self-attractive, not less \cite{Montero:2024qtz}. Recently, a positive mass theorem was constructed in the source-free standard quantized skew-whiffed DGKT case, in a given flux sector of the more restrictive gravity-scalar EFT \cite{Engelhardt:2026yzk}, strengthening the case for stability from a different angle.

Factoring all of this in, these specific vacua appear particularly robust against vacuum destabilisation. They were good stable non-supersymmetric vacua candidates to begin with, given how close they are to their supersymmetric cousins. From the domain-wall side, which brane configuration remains to potentially mediate decay? Maybe the non-supersymmetric quantum D4 analogue of \cite{Montero:2024qtz} could do the job. Another interesting possibility is to consider the stringy corrections coming from stacking some membranes together, these ``non-abelian'' domain-walls have been shown to sometime enhance brane repulsion \cite{Menet:2025mbi}. 

The only certainty is that skew-whiffed DGKT vacua, being so similar to their supersymmetric counterpart and admitting extremal probe branes, make for the perfect exploring ground to investigate exotic brane configurations.
\section*{Acknowledgments}
It is a pleasure to thank Michela Petrini and Alessandro Tomasiello for helpful discussions. The AI solver agent developed by Eliott Morgensztern \cite{Morgensztern:2026hij} was used to set some conventions and assist some calculations, primarily the numerical ones. The reproducible solver generated content can be found \href{https://github.com/VincentMenet/Backreacted-domain-walls-in-scale-separated-AdS-vacua}{here}\footnote{https://github.com/VincentMenet/Backreacted-domain-walls-in-scale-separated-AdS-vacua}. 
\appendix
\section{The interior of a finite-radius wall and the no-force identity}\label{app:noforce}
We extend here the obstruction to decaying exactly into an AdS vacua of \cite{Ghosh:2021lua} to include the presence of some membranes. 
As the only way to reach an AdS vacua in the instanton interior is to reach it everywhere, we further examine the possibility to satisfy
\begin{equation}
    \phi_-^a=\phi_\text{vacua},
    \qquad
    \phi_-^{a\prime}=0,
    \qquad
    V_{\rm -}(\phi_-)=-3/L_-^2
\end{equation}
everywhere in the membrane interior. The $\pm$ index denotes the exterior/interior of the membrane, and $L_-$ is the AdS radius of the interior vacua.
For general Einstein-scalar-membrane systems with action \eqref{eq:effL} and \eqref{eq:eqF4}, one can generalise the $\mathcal{N}=1$ supergravity no-force identity \cite[(2.22)]{Lanza:2020qmt} into
\begin{equation}
G^{ab}\partial_a\cT\partial_b\cT
-\frac{3}{2}\cT^2
=Z^{ij}q_iq_j.\label{eq:noforce}
\end{equation}
It represents the balance in the mutual forces between two parallel membranes conveyed by gravity, the scalars and the three-forms. For example, a membrane in $\mathcal{N}=1$ supergravity with the supersymmetric tension relation $\mathcal T=2M_P^2 e^{K/2}|\Delta W|$ satisfies the no-force identity \eqref{eq:noforce} identically\footnote{ This no-force identity is satisfied off-shell and regardless of whether or not the membrane and the vacua preserve supersymmetry. Here $K$ and $W$ are the standard K\"ahler potential and superpotential.}.

If the membrane is located at $\rho_w$, its radius is $R= a(\rho_w)$. Defining $k_\pm=a'_\pm/R$,
the bulk equations \eqref{eq:O4constraint} read
\begin{align}
    k_+^2
    &=R^{-2}
    +\frac16 G_{ab}\phi_+^{a\prime}\phi_+^{b\prime}
    -\frac{V_+}{3},\\
    k_-^2&=L_-^{-2}+R^{-2}.
\end{align}

The difference $k_+^2-k_-^2$ at the location of the membrane, using the Israel junction condition \eqref{eq:bubbleisrael} together with the no force-identity \eqref{eq:noforce}, can be massaged into
\begin{equation}
    \sqrt{1+L_-^{2}R^{-2}}
    =\frac{\mathcal PL_-}{3\mathcal T},
    \label{eq:exact_probe_condition}
\end{equation}
with $
\mathcal P
=q_i
\frac{\partial V(\phi;\, Q)}
{\partial Q_i}
\big|_{Q=Q_-}$. The right-hand side of \eqref{eq:exact_probe_condition} is evaluated at $\phi_-$. In the presence of fluxes, $\mathcal{P}$ is
the pressure exerted by the background fluxes on a probe membrane. Remarkably, an independent standard probe instanton calculation in the same $V_-$ vacua gives the exact same radial equilibrium condition.

Gravitational backreaction together with exterior scalar dressing therefore leave the probe equilibrium condition unchanged for membranes satisfying the no-force identity \eqref{eq:noforce}. In that case the probe extremality threshold is preserved.

The obstruction to tunnelling exactly into an AdS critical point, known for smooth instantons \cite{Ghosh:2021lua}, thus extends to charged membrane instantons, provided the membrane satisfies the no-force identity and is probe-extremal or sub-extremal in the prospective interior vacuum. 

We apply this result concretely in section \ref{sec:walls}, for specific AdS vacua. 

\bibliographystyle{JHEP}
\bibliography{biblio}
\end{document}